# Active Power Decoupling Under Non-Unity Power Factor for a Current-Fed DAB-Based Single-Stage Microinverter

Xipei Yu, *Student Member, IEEE*, Tianyi Jiang, *Student Member, IEEE*, Qiang Li, *Senior Member, IEEE,* Liyan Zhu, *Member, IEEE*

***Abstract*—Single-stage microinverters conventionally rely on bulky electrolytic capacitors to buffer the double-line-frequency power ripple, which limits their reliability and power density. This article repurposes the clamping capacitor of a current-fed dual active bridge (DAB) converter as an active power decoupling (APD) element, without adding any power-stage component. A modulation strategy with bidirectional power transfer is proposed so that APD is maintained not only under unity power factor but also under non-unity power factors, where the instantaneous output power reverses polarity near the grid zero crossings. The clamping capacitance and its peak voltage are selected from the APD and power transfer constraints. At the voltage zero crossings, the phase shift must reverse its polarity; a volt-second analysis of the DAB equivalent circuit shows that applying this step directly leaves a DC offset in the leakage inductor current, which is avoided by a blanking interval that starts and ends at the center of a DC side bridge voltage pulse. Under resistive, capacitive, and inductive loads, a 300W prototype suppresses the double-line-frequency input current with only 250 µF, more than 95% smaller than DAB-based passive decoupling, and reaches peak efficiency of 96.9% and a power density of 2.2 $W/cm^3$.**

## I. INTRODUCTION

PHotovoltaic (PV) installations continue to expand worldwide as climate and energy-security concerns drive policy and investment toward renewable energy [1], [2]. Microinverters are widely adopted in these systems because they perform maximum power point tracking (MPPT) for every module independently [3], [4]. Compared with string inverters, module-level MPPT recovers much of the energy lost to partial shading and module mismatch.

Microinverters are built with either two stages or a single stage [5], [6]. Two-stage designs [7], [8] buffer the double-line-frequency power ripple with a large electrolytic capacitor on the intermediate DC bus; this capacitor usually limits the lifetime of the microinverter, and the extra stage adds volume, cost, and loss [9].

A single-stage microinverter avoids a separate DC/AC stage and its regulated DC bus, which reduces size, part count, and cost [10]–[13], but must then buffer the double-line-frequency power pulsation itself, including at non-unity power factor (PF). With passive decoupling, the capacitor across the PV panel [9] must be very large because accurate MPPT requires an almost ripple-free panel voltage, and it brings back the electrolytic capacitors that the single-stage structure was meant to eliminate.

Active power decoupling (APD) instead stores the ripple energy in an element that tolerates a large voltage swing, so a much smaller capacitance suffices [14], [15]. The work in [16] stacks a full-bridge buffer in series with the power path but does not show complete ripple cancellation in hardware. The method in [17] integrates an interleaved buck stage with a center-tapped capacitor but needs a dedicated center-tapped transformer.

The approaches in [18], [19] repurpose the DC-blocking capacitor of a single-stage DAB microinverter for APD and claim arbitrary-PF operation, but still need a relatively large electrolytic capacitor. Moreover, [16], [17] consider only unidirectional power flow at unity PF, and [18], [19] provide at most steady-state waveforms at non-unity PF, without quantifying efficiency or loss under those conditions. To the best of the authors’ knowledge, no single-stage APD solution has been evaluated in terms of efficiency and loss under capacitive and inductive loads, where the instantaneous power reverses polarity.

This article addresses this gap with the current-fed DAB microinverter in Fig. 1, whose clamping capacitor serves as the APD buffer and whose modulation transfers power in both directions. Beyond [18], [19], the proposed modulation is validated in Section V under resistive, capacitive, and inductive loads with waveforms, measured efficiency, and a loss breakdown for each load.

The major contributions of this work are as follows:

1) **Intrinsic APD by repurposing the clamping capacitor:** The ripple energy is stored in the existing clamping capacitor, so no power-stage component is added, and the decoupling capacitance is more than 95% smaller than with DAB-based passive decoupling (250 µF versus about 10 mF).
2) **Modulation strategy for APD under non-unity PF:** A modulation scheme with bidirectional power transfer, derived from the four operating modes of a grid cycle, maintains APD under capacitive and inductive loads, where the instantaneous output power reverses polarity near the zero crossings.
3) **Zero-crossing transition with circuit-level analysis:** The polarity reversal of the phase shift at the voltage zero crossings is analyzed on the DAB equivalent circuit, which shows that a direct step leaves a DC offset in the leakage-inductor current; a blanking interval that starts and ends at the center of a DC side bridge voltage pulse, where the leakage-inductor current crosses zero, avoids this offset.

This article focuses on the modulation strategy and the steady-state operation of the converter. MPPT is assumed to hold the input voltage $V_{in}$ constant over a grid cycle, which APD makes possible by keeping the panel-voltage ripple small. The passive loads are used to reproduce the required PF conditions independently of grid synchronization. This setup allows the proposed power-stage modulation and zero-crossing transition to be evaluated under controlled leading and lagging operating conditions. Grid-current regulation, PLL dynamics, and grid-impedance interactions are not evaluated in this work and are beyond the scope of the present experimental verification.

The remainder of this article is organized as follows. Section II presents the topology, its two design objectives, the DAB operation modes, and the resulting constraints on $C_p$. Section III describes the four operating modes over a grid cycle and how they connect. Section IV analyzes the phase-shift step at the voltage zero crossings, introduces the blanking interval that bridges it, describes the resulting operation, and summarizes the control implementation. Section V reports the experimental results, and Section VI concludes the article.

## II. TOPOLOGY AND DESIGN OBJECTIVES

This section introduces the current-fed DAB topology and the principle of using its clamping capacitor for APD. It then derives the two system objectives, a sinusoidal AC output and APD, which must both be met with the two control variables $d_p$ and $\varphi$, and the resulting constraints on $C_p$.

### *A. Current-Fed DAB Topology*

The proposed single-stage microinverter is shown in Fig. 1, where $V_{in}$ is the input voltage. On the primary side, $S_1$–$S_4$ form two synchronous boost legs that, together with the coupled boost inductors $L_{g1}$ and $L_{g2}$, constitute a two-phase interleaved boost front end, with the clamping capacitor $C_p$ connected across the bridge. The same switches also generate a high-frequency rectangular voltage $V_{AB}$ with an amplitude above $V_{in}$, which drives a transformer with a turns ratio of $1:N$ ($N = 1$ in the prototype) and magnetizing inductance $L_m$ through the leakage inductance $L_k$.

On the secondary side, two bidirectional GaN switches $G_5$ and $G_6$, each with two independent gates ($G_{5a}/G_{5b}$ and $G_{6a}/G_{6b}$), form a half-bridge matrix converter with the split capacitors $C_{s1}$ and $C_{s2}$ between the transformer and the grid $V_{AC}$. The primary and secondary bridges together form a DAB whose power flow is set by the primary duty ratio $d_p$ and the phase shift $\varphi$ between $V_{AB}$ and the secondary bridge voltage $V_{CD}$, with $\varphi$ normalized to the switching period $T_s$ ($\varphi = 0.25$ corresponds to a 90° shift).

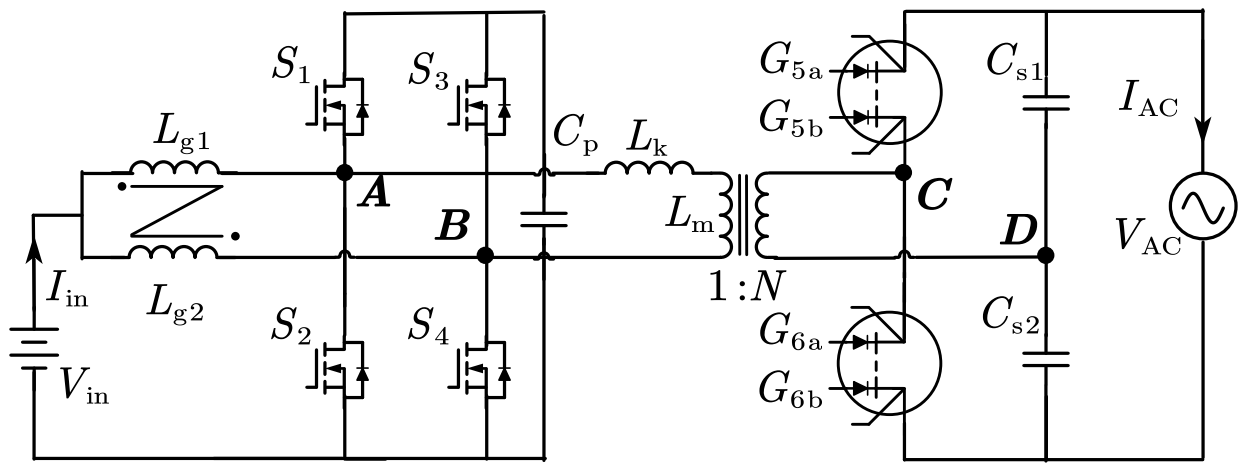

Fig. 1. Proposed single-stage microinverter topology.

### *B. Objective 1: Sinusoidal AC Output*

The output current $I_{AC}(t)$ and the grid voltage $V_{AC}(t)$ are plotted in blue and red in Fig. 2(a) and are given by

$$I_{AC}(t) = I_{ACmax}\sin(\omega_g t), V_{AC}(t) = V_{ACmax}\sin(\omega_g t + \theta) \tag{1}$$

where $\theta$ is the phase difference between $V_{AC}$ and $I_{AC}$. $\theta > 0$ means lagging and $\theta < 0$ means leading. The instantaneous output power $P_{AC}$ is the product of $V_{AC}$ and $I_{AC}$, as shown in Fig. 2(b):

$$P_{AC}(t) = \frac{V_{ACmax} I_{ACmax}}{2}[\cos\theta - \cos(2\omega_g t + \theta)] \tag{2}$$

Equation (2) shows that $P_{AC}(t)$ consists of two parts: the average output power $P_{avg} = \frac{V_{ACmax} I_{ACmax}\cos\theta}{2}$ and a double-line-frequency component $P_{com} = \frac{V_{ACmax} I_{ACmax}\cos(2\omega_g t + \theta)}{2}$.

The converter therefore has two objectives. The first is the AC output: the converter must deliver the required power to the grid with a sinusoidal output current at the desired phase relative to the grid voltage. The second is APD: the converter itself must buffer $P_{com}$, which requires the power absorbed by $C_p$ to match $P_{com}$ at every instant. Both objectives must be met with only two control variables, $d_p$ and $\varphi$: as shown below, $d_p$ is dictated by the APD requirement, and $\varphi$ is then solved to produce the required output current.

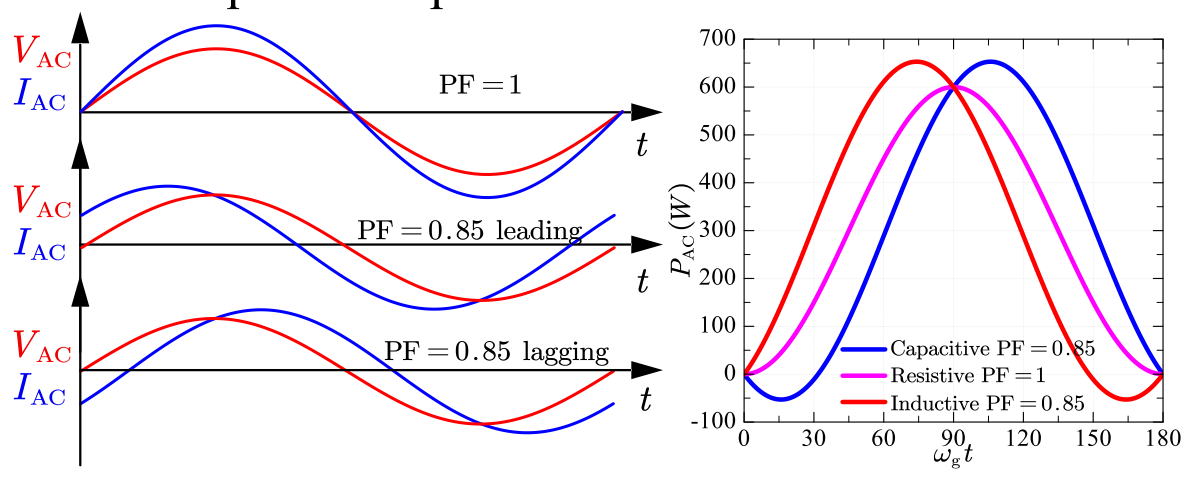

(a) (b)

Fig. 2. (a) Output waveforms of the single-stage microinverter. (b) Instantaneous output power at different PFs.

### *C. Objective 2: APD*

$P_{com}$ is the difference between $P_{avg}$ and $P_{AC}$. Because a single-stage converter has no intermediate DC bus, this power must be buffered within the converter itself; the energy to be buffered is calculated as the integral of $P_{com}$ in (2):

$$E = \int_{t_0}^{t} P_{com}(t')dt' = \frac{P_{avg}}{2\omega_g\cos\theta}\sin(2\omega_g t + \theta) \tag{3}$$

With passive decoupling, this energy is stored in a capacitor across the PV panel [20], [21]. For 300 W, $V_{in}$ = 40 V, and a peak-to-peak panel-voltage ripple of 5% (2 V) for accurate MPPT, about 10 mF is needed, and even more at non-unity PF, where the ripple power is larger. Such a capacitor dominates the converter volume and limits the power density. The topology in Fig. 1 avoids this capacitor by using its interleaved boost front end for APD: the voltage $U_{cp}$ across the clamping capacitor $C_p$ varies within each grid cycle, so that $C_p$ itself absorbs $P_{com}$. The energy absorbed by $C_p$ from $t_0$ to $t$ is

$$E_c = \int_{t_0}^{t} U_{cp} I_{cp} d\tau = \frac{C_p}{2}[U_{cp}^2(t) - U_{cp}^2(t_0)] \tag{4}$$

where $U_{cp}(t)$ denotes the instantaneous $C_p$ voltage.

To achieve APD, this energy must equal the ripple energy $E$ at every instant, which gives the voltage across $C_p$:

$$U_{cp}(t) = \sqrt{\frac{P_{avg}}{\omega_g C_p\cos\theta}\sin(2\omega_g t + \theta) + U_{cp}^2(t_0)} \tag{5}$$

The maximum of $U_{cp}(t)$ must not exceed the voltage $U_{cpmax}$ chosen for the clamping capacitor. Setting this maximum equal to $U_{cpmax}$ gives the initial value

$$U_{\mathrm{cp}}(t_0) = \sqrt{U_{\mathrm{cpmax}}^2 - \frac{P_{\mathrm{avg}}}{\omega_{\mathrm{g}} C_{\mathrm{p}} \cos\theta}} \tag{6}$$

Using (6), the voltage across $C_p$ can be derived as follows:

$$U_{\mathrm{cp}}(t) = \sqrt{\frac{P_{\mathrm{avg}}}{\omega_{\mathrm{g}} C_{\mathrm{p}} \cos\theta} \sin(2\omega_{\mathrm{g}} t + \theta) - \frac{P_{\mathrm{avg}}}{\omega_{\mathrm{g}} C_{\mathrm{p}} \cos\theta} + U_{\mathrm{cpmax}}^2} \tag{7}$$

From the voltage gain of the boost leg, the duty ratio $d_p$ of $S_1$ follows as:

$$d_{\mathrm{p}}(t) = \frac{V_{\mathrm{in}}}{\sqrt{\frac{P_{\mathrm{avg}}}{\omega_{\mathrm{g}} C_{\mathrm{p}} \cos\theta} \sin(2\omega_{\mathrm{g}} t + \theta) - \frac{P_{\mathrm{avg}}}{\omega_{\mathrm{g}} C_{\mathrm{p}} \cos\theta} + U_{\mathrm{cpmax}}^2}} \tag{8}$$

As indicated by (7) and (8), $U_{cp}(t)$ and $d_p(t)$ under different PFs and $C_p$ when $V_{in} = 60$ V are plotted in Fig. 3(a) and (b). Because the DC side devices are rated at 150 V, $U_{cpmax}$ is set to 120 V to leave a margin on the drain–source voltage.

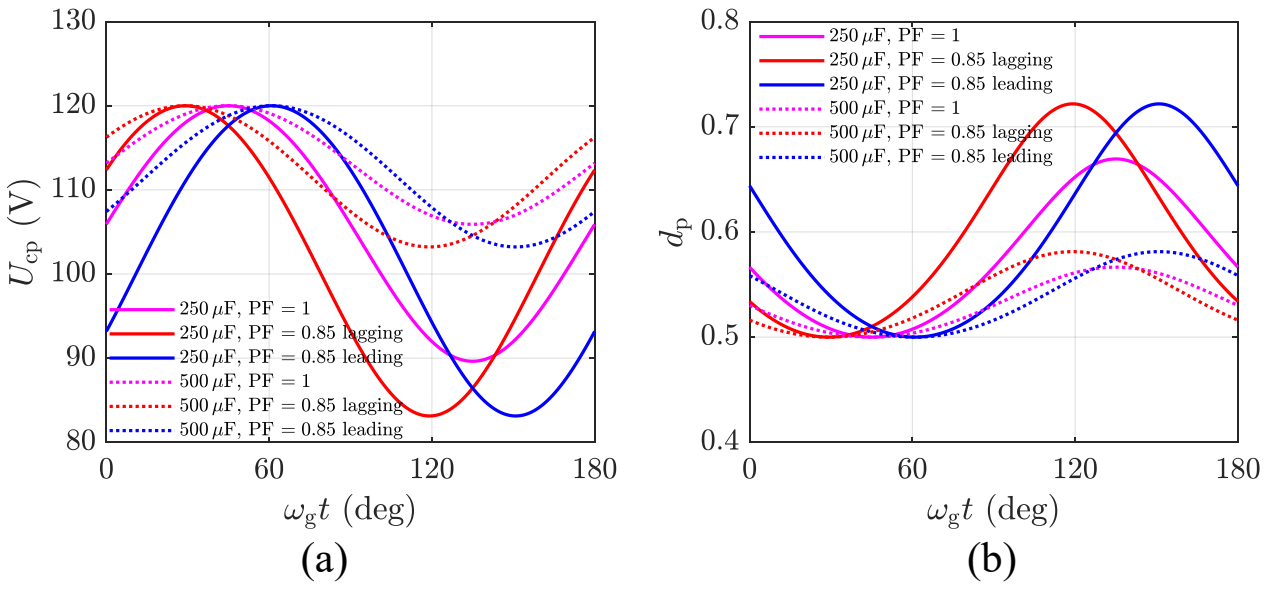

Fig. 3. (a) $U_{cp}$ and (b) $d_p$ over a half grid cycle for different $C_p$ values and PFs.

### *D. DAB Operation Modes*

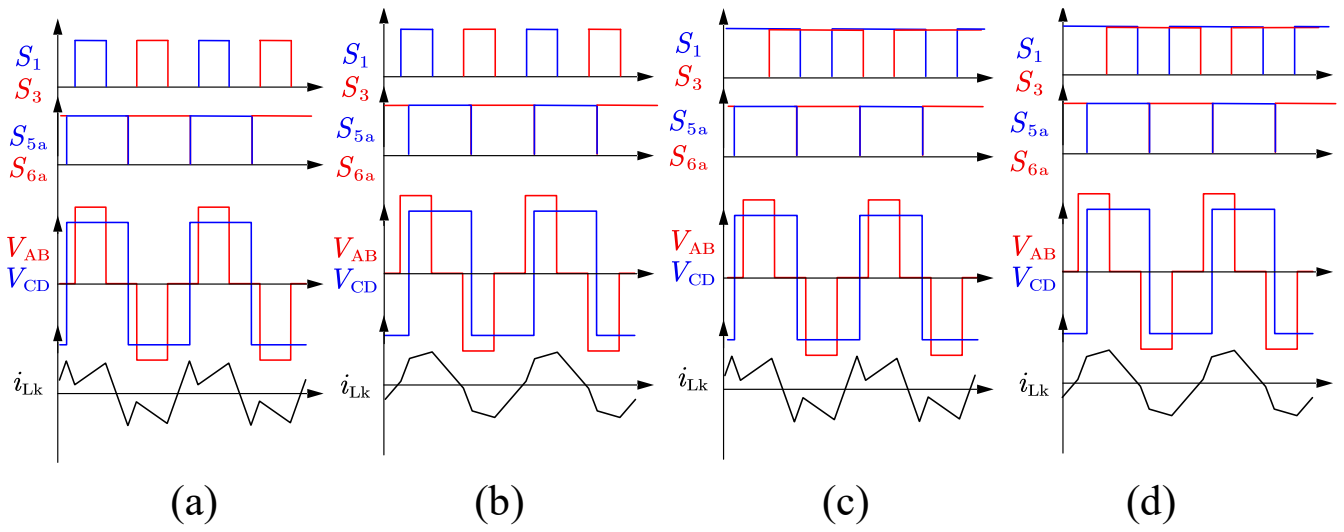

Fig. 4. Key waveforms of DAB operation modes A–D.

TABLE I
OUTPUT POWER UNDER FOUR OPERATION MODES

| Mode | Output power | Mode | Output power |
| --- | --- | --- | --- |
| A | $\frac{2d_{\mathrm{p}}\varphi T_{\mathrm{s}} V_{\mathrm{AB}} V_{\mathrm{CD}}}{N L_{\mathrm{k}}}$ | B | $\frac{(4d_{\mathrm{p}} - 4d_{\mathrm{p}}^2 - 16\varphi^2 - 1 + 8\varphi) T_{\mathrm{s}} V_{\mathrm{AB}} V_{\mathrm{CD}}}{8 N L_{\mathrm{k}}}$ |
| C | $\frac{2(1 - d_{\mathrm{p}})\varphi T_{\mathrm{s}} V_{\mathrm{AB}} V_{\mathrm{CD}}}{N L_{\mathrm{k}}}$ | D | $\frac{(4d_{\mathrm{p}} - 4d_{\mathrm{p}}^2 - 16\varphi^2 - 1 + 8\varphi) T_{\mathrm{s}} V_{\mathrm{AB}} V_{\mathrm{CD}}}{8 N L_{\mathrm{k}}}$ |

With $d_p$ fixed by (8), $\varphi$ is left to set the power transferred through the DAB and thus the output current. Depending on $d_p$ and $\varphi$, the DAB operates in one of the four modes in Fig. 4. These DAB modes describe the switching pattern within one switching period. For $d_p < 0.5$, the DAB operates in DAB mode A shown in Fig. 4(a) for $\varphi \leq (1 - 2d_p)/4$ and in DAB mode B shown in Fig. 4(b) otherwise; for $d_p > 0.5$, the DAB operates in DAB mode C shown in Fig. 4(c) for $\varphi \leq (2d_p - 1)/4$ and in DAB mode D shown in Fig. 4(d) otherwise. In DAB modes A and C, each active $V_{AB}$ pulse lies within one half period of $V_{CD}$, whereas in DAB modes B and D it overlaps an edge of $V_{CD}$. In each mode, $i_{Lk}$ is set by the voltage difference between the two bridges across $L_k$, so the power transferred over a switching period, listed in TABLE I with $V_{CD}$ referred to the DC side, depends on both $d_p$ and $\varphi$. Since $d_p$ is already set by the APD requirement, $\varphi$ is obtained at each instant by equating the power in TABLE I with $P_{AC}(t)$ in (2), which yields the sinusoidal output current.

### *E. $C_p$ Constraints*

#### *1) APD Constraint*

Continuous boost operation requires $d_p(t)$ to stay below 1, which leads to the constraint in (9):

$$C_{\mathrm{p}} > \frac{2P_{\mathrm{avg}}}{\omega_{\mathrm{g}} \cos\theta (U_{\mathrm{cpmax}}^2 - V_{\mathrm{in}}^2)} \tag{9}$$

#### *2) Power-Transfer Constraint*

According to TABLE I, the power in DAB modes A and C rises linearly with $\varphi$ up to the mode boundary, where it equals the power in DAB mode B or D. In DAB modes B and D, the power is a quadratic function of $\varphi$ with its maximum at $\varphi = 0.25$, which is larger than the boundary $(1 - 2d_p)/4$ or $(2d_p - 1)/4$ for any $d_p$ between 0 and 1. For a given $d_p$, the DAB therefore transfers its maximum power at $\varphi = 0.25$ in DAB mode B ($d_p < 0.5$) or D ($d_p > 0.5$), and DAB modes A and C never set this limit. Through this maximum, the $d_p$ trajectory set by the APD requirement in (8) limits the power that can be transferred at each instant, which gives a second constraint on $C_p$:

$$C_{\mathrm{p}} > \frac{P_{\mathrm{avg}}}{\omega_{\mathrm{g}} \cos\theta} \cdot \frac{1 - \sin(2\omega_{\mathrm{g}} t + \theta)}{U_{\mathrm{cpmax}}^2 - \left(\frac{V_{\mathrm{in}}^2}{V_{\mathrm{in}} - 2N L_{\mathrm{k}} f_{\mathrm{s}} I_{\mathrm{ACmax}} |\sin(\omega_{\mathrm{g}} t)|}\right)^2} \tag{10}$$

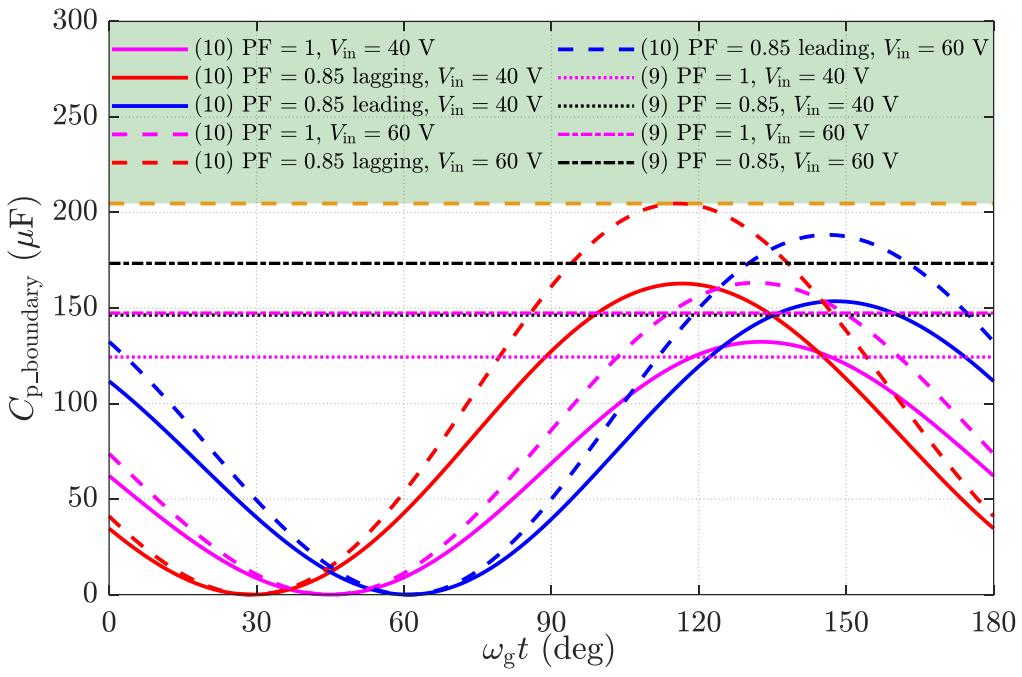

Fig. 5. Design boundary of $C_p$ from the APD and power-transfer constraints.

Combining (9) and (10) gives the $C_p$ boundary in Fig. 5. The prototype uses $C_p = 250$ μF, which lies above the boundary for all three load conditions.

## III. FOUR OPERATING MODES OVER A GRID CYCLE

Because the sign of $P_{AC}$ is set by the polarities of $V_{AC}$ and $I_{AC}$, a grid cycle divides into four operating modes. This section describes the circuit state and transformer waveforms in each mode and then connects the four modes over a grid cycle.

### *A. Mode Division*

The boundaries of the modes are the zero crossings of $I_{AC}$ at $\omega_g t = 0, \pi$ and of $V_{AC}$ at $\omega_g t = -\theta, \pi - \theta$. Fig. 6 shows the four modes for a capacitive load. In mode 1 ($I_{AC} > 0$, $V_{AC} < 0$) and mode 3 ($I_{AC} < 0$, $V_{AC} > 0$), $P_{AC}$ is negative and power flows from the AC side back to the DC side; in mode 2 ($I_{AC} > 0$, $V_{AC} > 0$) and mode 4 ($I_{AC} < 0$, $V_{AC} < 0$), $P_{AC}$ is positive and power flows from the DC side to the AC side. Within each mode, two polarities play different roles. $V_{AC}$ polarity selects which AC side gate pair is modulated, whereas $\varphi$ polarity sets the direction of power flow through $L_k$: a positive $\varphi$ transfers power from the DC side to the AC side, and a negative $\varphi$ transfers it in the reverse direction. Therefore, $\varphi$ is positive in modes 2 and 4 and negative in modes 1 and 3, as summarized in TABLE II.

TABLE II
RELATION BETWEEN THE POLARITIES OF $V_{AC}$, $I_{AC}$, AND $\Phi$

| Mode | $V_{AC}$ | $I_{AC}$ | Pair kept on | Power flow | $\varphi$ polarity |
|---|---|---|---|---|---|
| 2 | > 0 | > 0 | $G_{5b}$, $G_{6b}$ | Forward | Positive |
| 3 | > 0 | < 0 | $G_{5b}$, $G_{6b}$ | Reverse | Negative |
| 1 | < 0 | > 0 | $G_{5a}$, $G_{6a}$ | Reverse | Negative |
| 4 | < 0 | < 0 | $G_{5a}$, $G_{6a}$ | Forward | Positive |

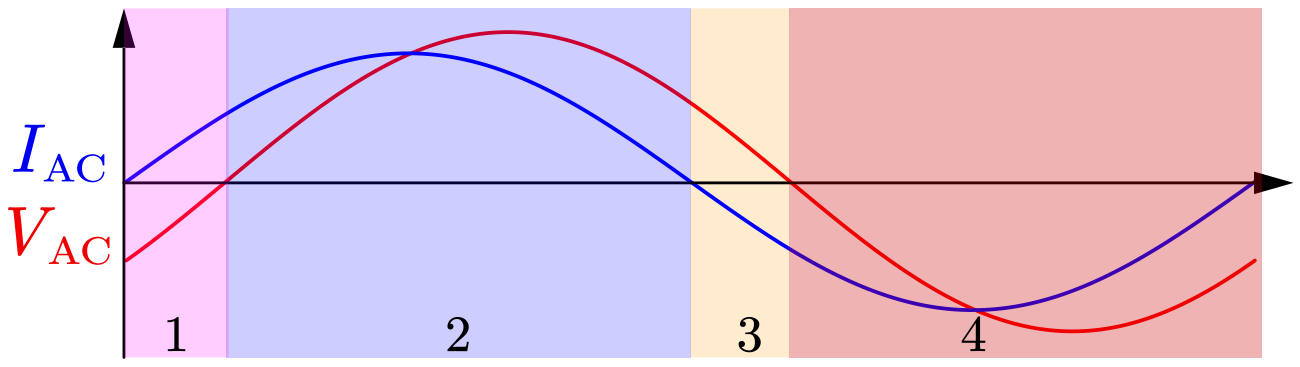

Fig. 6. Division of a grid cycle into four operating modes under capacitive load.

### *B. Operation in Each Mode*

In mode 1 shown in Fig. 7, $I_{AC}$ is positive while $V_{AC}$ is still negative, so $G_{5b}$ and $G_{6b}$ form the modulated pair on the AC side, and $P_{AC} < 0$. To return this power from the AC side to the DC side, $V_{CD}$ leads $V_{AB}$, i.e., $\varphi < 0$, and $i_{Lk}$ transfers energy from the grid to $C_p$. The duty ratio $d_p$ is set by (8), and $\varphi$ is obtained from the DAB power-transfer expression in TABLE I. Because $|P_{AC}|$ grows from zero at the current zero crossing, $\varphi$ starts from zero and decreases until the voltage zero crossing at the end of the mode.

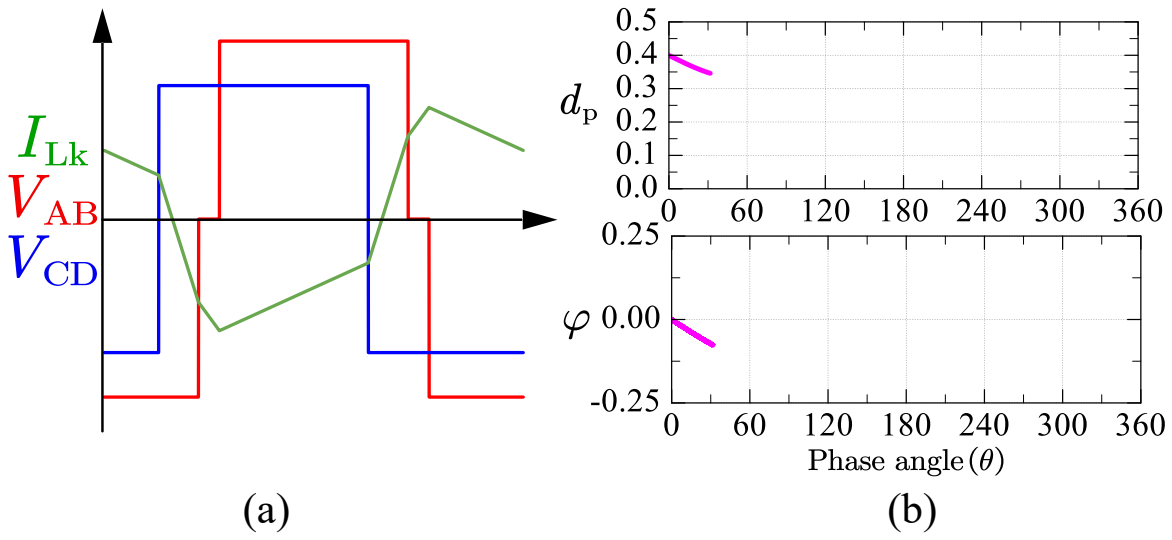

Fig. 7. Mode 1 ($I_{AC} > 0$, $V_{AC} < 0$): (a) transformer waveforms and (b) $d_p$ and $\varphi$.

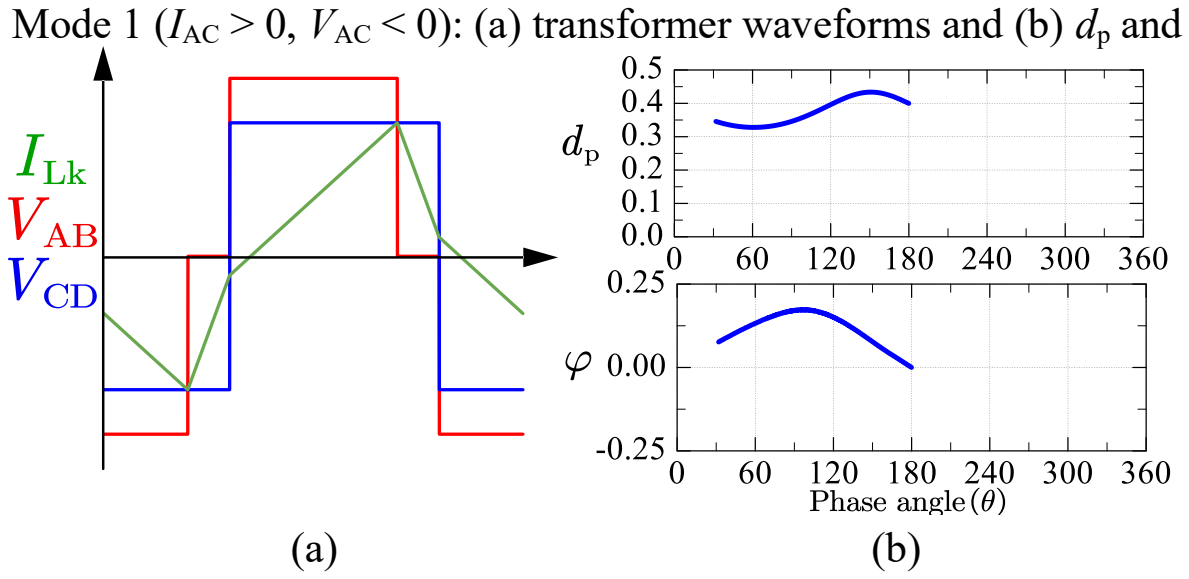

Fig. 8. Mode 2 ($I_{AC} > 0$, $V_{AC} > 0$) (a) transformer waveforms (b) $d_p$ and $\varphi$.

In mode 2, shown in Fig. 8, both $V_{AC}$ and $I_{AC}$ are positive, $G_{5a}$ and $G_{6a}$ form the modulated pair, and $P_{AC} > 0$. $V_{AB}$ leads $V_{CD}$, i.e., $\varphi > 0$, and $i_{Lk}$ delivers energy to the grid.

Modes 3 and 4, shown in Fig. 9 and Fig. 10, mirror modes 1 and 2 in the negative half-cycle of $I_{AC}$. In mode 3, $I_{AC} < 0$ while $V_{AC} > 0$, so $G_{5a}$ and $G_{6a}$ remain the modulated pair, $P_{AC} < 0$, and $\varphi < 0$; in mode 4, both quantities are negative, $G_{5b}$ and $G_{6b}$ are modulated, and $\varphi > 0$. Since $U_{cp}$, $d_p$, and $P_{AC}$ all repeat at twice the line frequency, the trajectories of $d_p$ and $\varphi$ in modes 3 and 4 repeat those in modes 1 and 2.

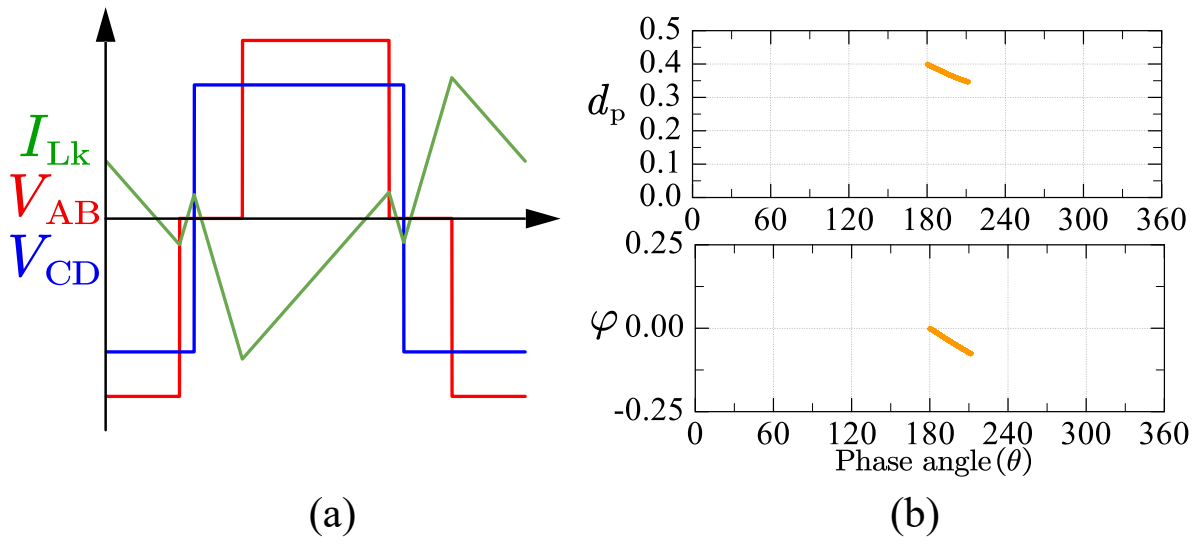

Fig. 9. Mode 3 ($I_{AC} < 0$, $V_{AC} > 0$): (a) transformer waveforms and (b) $d_p$ and $\varphi$.

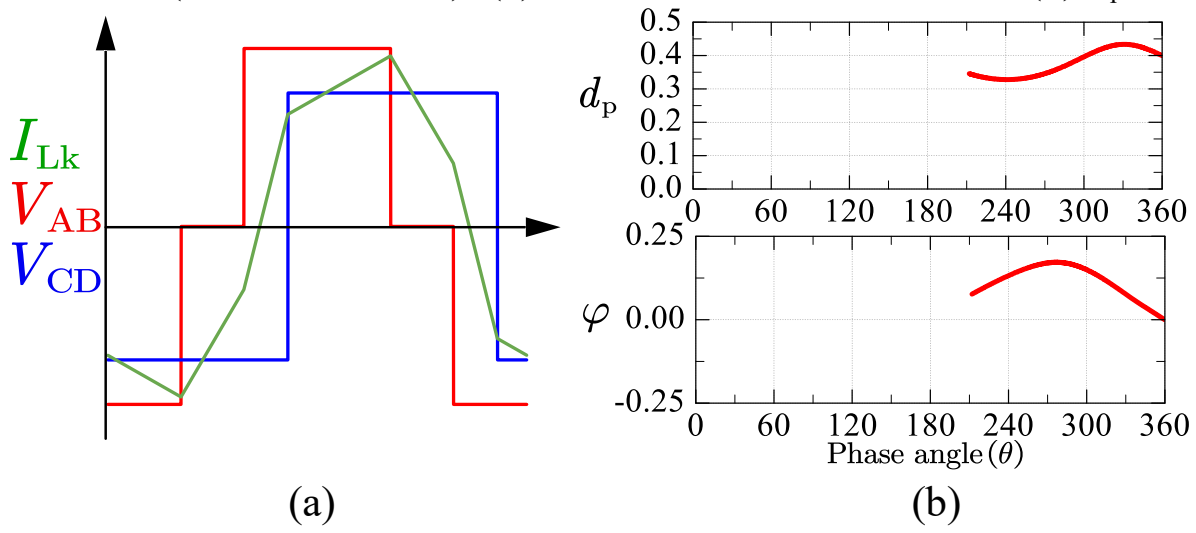

Fig. 10. Mode 4 ($I_{AC} < 0$, $V_{AC} < 0$): (a) transformer waveforms and (b) $d_p$ and $\varphi$.

### *C. Connection of the Four Modes*

Connecting the four modes yields the trajectories of $d_p$ and $\varphi$ over a grid cycle in Fig. 11.

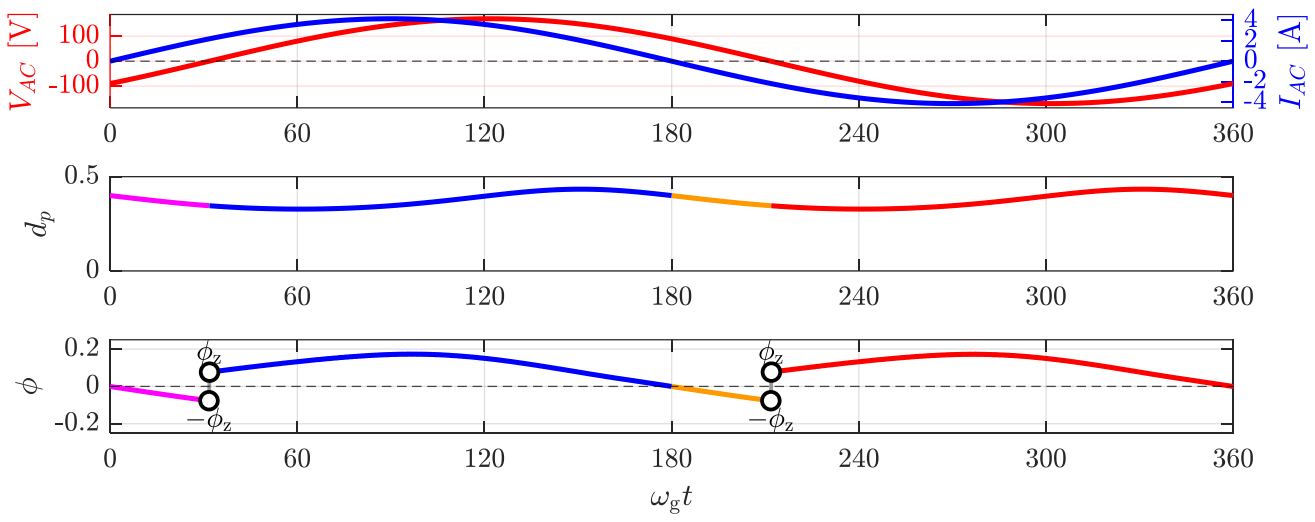

Fig. 11. Trajectories of $d_p$ and $\varphi$ over a grid cycle by connecting the four modes.

$d_p$ is continuous because it follows the voltage of $C_p$. $\varphi$ is continuous at the current zero crossings, where $P_{AC}$ and $I_{AC}$ pass through zero together, but steps at the voltage zero crossings. This step must be bridged by the control described in Section IV. Along these trajectories, the DAB also moves between the modes of Fig. 4. Where $\varphi$ passes through zero, at the current zero crossings, the DAB operates in DAB mode A ($d_p < 0.5$) or C ($d_p > 0.5$); as $|\varphi|$ grows with $|P_{AC}|$, it moves into DAB mode B or D once $|\varphi|$ exceeds the boundary given in Section II-D. In Fig. 11, $d_p$ stays below 0.5, so only DAB modes A and B occur, whereas at $V_{in} = 60$ V, $d_p \geq 0.5$ over the whole cycle, as shown in Fig. 3(b), and DAB modes C and D occur instead. The grid-cycle modes 1–4 thus set the polarity of $\varphi$ and the AC side gate pair in TABLE II, whereas the DAB modes A–D set which expression in TABLE I gives $|\varphi|$.

## IV. ZERO-CROSSING TRANSITION AND CONTROL IMPLEMENTATION

This section analyzes the step of $\varphi$ at the voltage zero crossings on the DAB equivalent circuit, introduces the blanking interval that bridges it, describes the resulting operation, and summarizes the control implementation.

### *A. Phase-Shift Step at Voltage Zero Crossing*

As shown in Fig. 11, $\varphi$ behaves differently at the two kinds of zero crossings. At a current zero crossing, $P_{AC}$ and $I_{AC}$ pass through zero together, so the power to be transferred, and with it $\varphi$, goes to zero continuously. At a voltage zero crossing, $P_{AC}$ also passes through zero, but only because $V_{CD}$ vanishes; $I_{AC}$ is still finite. Since the AC side gate pair that is kept on follows the polarity of $V_{AC}$ (TABLE II), the AC side bridge passes $i_{Lk}$ to the grid with the opposite sign after the crossing. $\varphi$ must therefore reverse its polarity to keep $I_{AC}$ continuous, while its magnitude stays finite to carry the nonzero $I_{AC}$. The resulting step in $\varphi(t)$ is analyzed below.

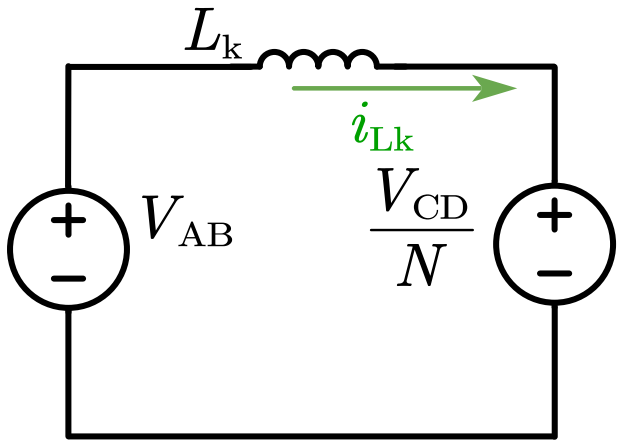

Fig. 12. DAB equivalent circuit at voltage zero crossing referred to DC side.

The origin of this step, and its effect on the circuit, follow from the DAB formed by the two bridges and $L_k$. Referred to the DC side, the DAB reduces to the equivalent circuit in Fig. 12, in which the DC side bridge applies $V_{AB}$ and the AC side bridge applies $V_{CD}/N$ to $L_k$:

$$L_k \frac{\mathrm{d}i_{Lk}}{\mathrm{d}t} = V_{AB} - \frac{V_{CD}}{N} \tag{11}$$

Within one switching period, the DC side bridge passes through the states in Fig. 13. For $d_p < 0.5$, which holds at the voltage zero crossings in all tests of Section V, $S_1$ and $S_4$ apply $V_{AB} = +U_{cp}$ and $S_2$ and $S_3$ apply $V_{AB} = -U_{cp}$, each for $d_pT_s$, and $S_2$ and $S_4$ apply $V_{AB} = 0$ for the rest of the period; for $d_p > 0.5$, the zero state is formed by $S_1$ and $S_3$ instead. In either case, $i_{Lk}$ flows through $C_p$ only in the two active states.

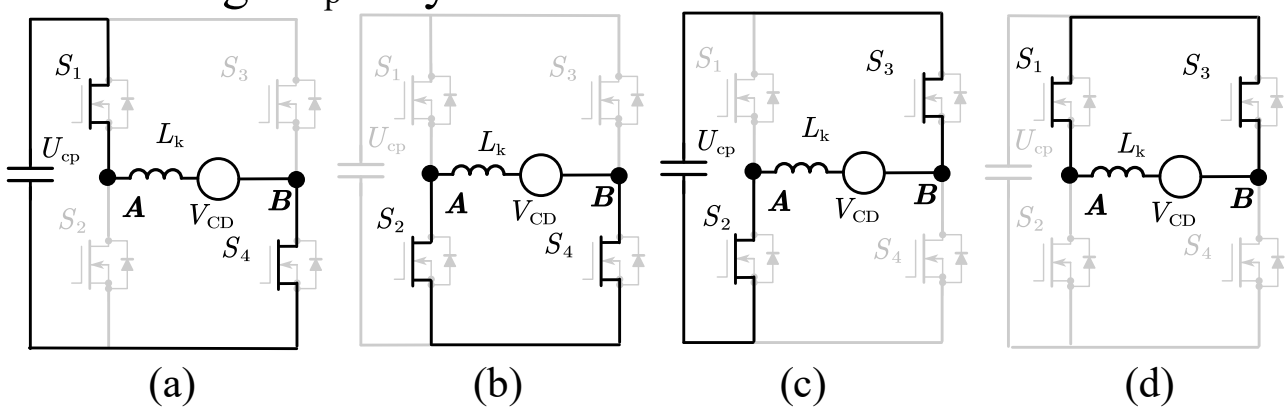

Fig. 13. DC side bridge operation and $i_{Lk}$ path at voltage zero crossing, with input boost inductors omitted. (a) $S_1$ and $S_4$ conduct, $V_{AB}=+U_{cp}$. (b) $S_2$ and $S_4$ conduct, $V_{AB}=0$. (c) $S_2$ and $S_3$ conduct, $V_{AB}=-U_{cp}$. (d) $S_1$ and $S_3$ conduct, $V_{AB}=0$.

The AC side bridge connects node C to the positive or the negative rail of the split capacitors, for half a period each, so that $V_{CD} = \pm|V_{AC}|/2$. At a voltage zero crossing, $V_{CD}$ approaches zero, and the AC side bridge no longer applies a voltage to $L_k$. $i_{Lk}$ is then set by the DC side states alone and it rises by

$$\Delta I = \frac{U_{cp}\, d_p T_s}{L_k} = \frac{V_{in}}{L_k f_s} \tag{12}$$

This rise occurs in the ($S_1$, $S_4$) state, where (8) has been used; $i_{Lk}$ then stays constant in the zero state and falls by $\Delta I$ in the ($S_2$, $S_3$) state. This trapezoidal current is the same on both sides of the zero crossing.

The AC side bridge passes to the grid the part of $i_{Lk}$ that flows during the half period in which node C is connected to the positive rail. With this half period centered $\varphi T_s$ after the center of the ($S_1$, $S_4$) state, the average of $i_{Lk}$ over it is $2\varphi\Delta I$, and because the two split capacitors share this current, the grid current is $\varphi\Delta I/N$. Equating it to its required value at the voltage zero crossing, $I_{ACmax}|\sin\theta|$, gives the magnitude of $\varphi$ at the voltage zero crossing $\varphi_z$ in Fig. 11:

$$\varphi_z = \frac{N L_k f_s I_{ACmax} |\sin\theta|}{V_{in}} \tag{13}$$

At the voltage zero crossing, $\varphi$ thus changes from $-\varphi_z$ to $+\varphi_z$. Fig. 14 redraws the trajectories of Fig. 11 in polar coordinates, in which the grid cycle forms a closed path: the trajectory of $d_p$ is closed and smooth, whereas that of $\varphi$ breaks at the voltage zero crossings. In steady state, the step is only a shift in timing: the AC side transitions move by $2|\varphi_z|T_s$ relative to the DC side states, whereas $i_{Lk}$ and $I_{AC}$ remain continuous.

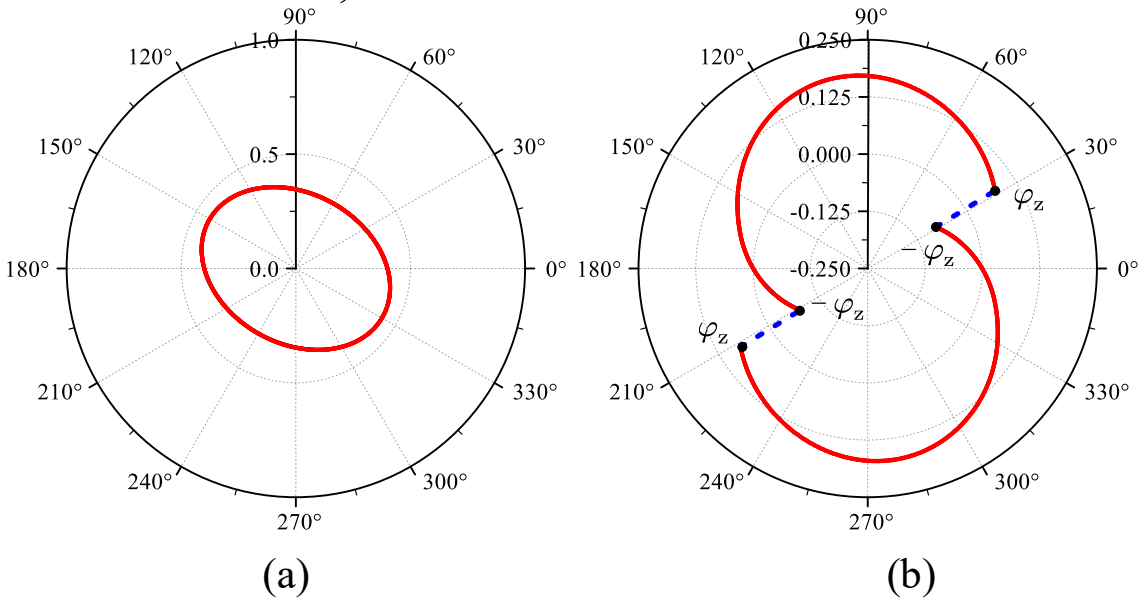

Fig. 14. $d_p$ and $\varphi$ trajectories over grid cycle in polar coordinates. (a) $d_p$. (b) $\varphi$.

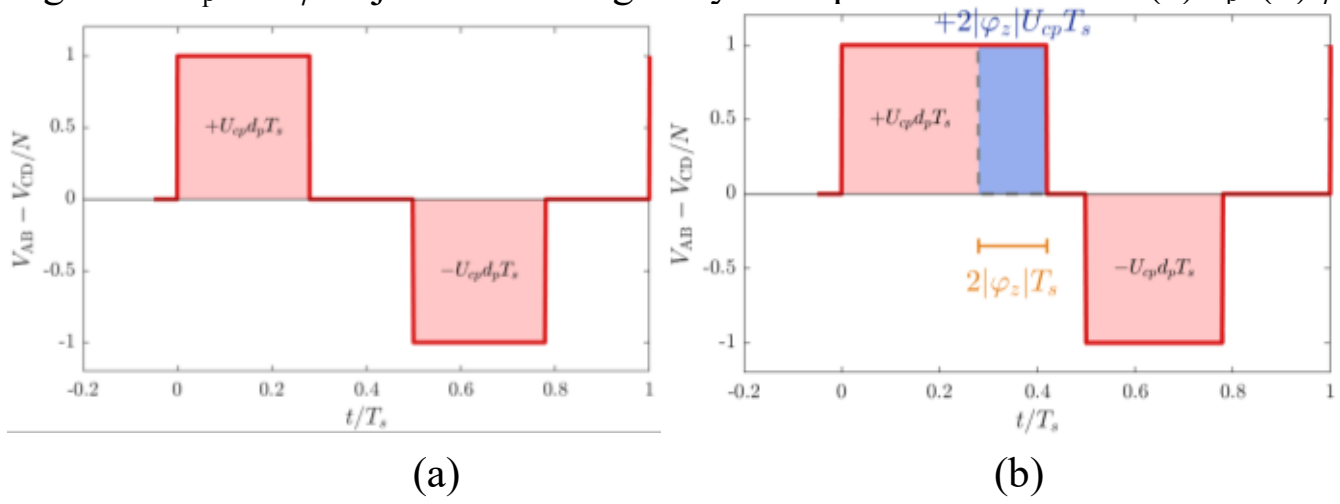

Fig. 15. Voltage $V_{AB} - V_{CD}/N$, normalized to $U_{cp}$, over one switching period at the voltage zero crossing: (a) steady state, in which the volt-seconds balance; (b) switching period of a direct step of $\varphi$, in which the positive $V_{AB}$ pulse is extended by $2|\varphi_z|T_s$ and leaves a volt-second error of $2|\varphi_z|U_{cp}T_s$.

The difficulty lies in the switching period in which the step is applied. In the prototype, $\varphi$ is set through the DC side carrier $C_{pri}$, so a direct step shifts the DC side states by $2|\varphi_z|T_s$ within this period. Integrated over this switching period, the equivalent circuit of Fig. 12 gives

$$L_k \Delta i_{Lk} = \int_{t_0}^{t_0+T_s} V_{AB}\, \mathrm{d}t - \int_{t_0}^{t_0+T_s} \frac{V_{CD}}{N}\, \mathrm{d}t = \lambda_{AB} - \frac{\lambda_{CD}}{N} \tag{14}$$

where $\lambda_{AB}$ and $\lambda_{CD}$ are the integrals of $V_{AB}$ and $V_{CD}$ over the switching period.

In steady state, each bridge balances its own volt-seconds, and both $\lambda_{AB}$ and $\lambda_{CD}$ are zero shown in Fig. 15(a). The step through $C_{pri}$, however, acts on the DC side only: it changes $\lambda_{AB}$ by $2|\varphi_z|U_{cp}T_s$, whereas $\lambda_{CD}$ is not affected shown in Fig. 15(b), so that over the switching period of the step:

$$(L_k \Delta i_{Lk})_+ = 2|\varphi_z|U_{cp}T_s, (L_k \Delta i_{Lk})_- = -2|\varphi_z|U_{cp}T_s \tag{15}$$

where the subscript + denotes a step that delays the DC side states, as for the inductive load, and − a step that advances them, as for the capacitive load. The AC side cannot compensate this error, because $V_{CD}$ is only a few volts near the voltage zero crossing. The error therefore remains in $L_k$ and shifts $i_{Lk}$ by a DC offset, whose magnitude is set by the volt-second error in (15) and is comparable to the peak of the trapezoidal current itself. The offset depends on the instant at which $\varphi$ is updated within the switching period: it is largest for an update during an active $V_{AB}$ pulse and vanishes only at isolated instants, so it cannot be avoided by timing the update alone. Since the loop formed by $L_k$ and $L_m$ has little resistance, the offset decays only over many switching periods. A similar effect is reported in [18], where a jump in the duty ratio causes a ripple in the tank current. Fig. 16 confirms this behavior experimentally. In a low-voltage test at $V_{in} = 6$ V, $\varphi$ is stepped directly at the voltage zero crossing, where $V_{CD}$ reverses its polarity, without the blanking interval. After the step, the trapezoidal $I_{AB}$ is shifted downward as a whole and remains below zero for almost the entire switching period, so a DC offset comparable to the peak of the trapezoid appears, as predicted by (15). The offset is still present at the end of the record, more than ten switching periods after the step, which confirms the low damping of the loop formed by $L_k$ and $L_m$. Because the offset scales with $U_{cp}$, the direct step is tested only at reduced voltage to avoid overstressing the devices.

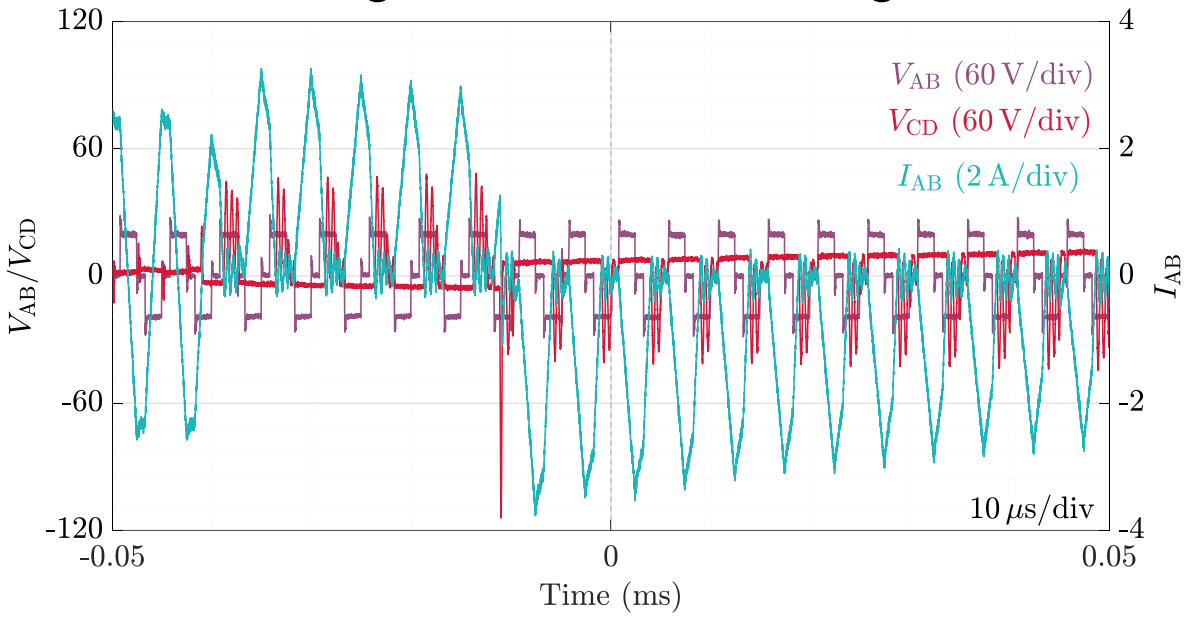

Fig. 16. Measured waveforms around a voltage zero crossing with no blanking interval (low-voltage test, $V_{in} = 6$ V): $V_{AB}$ (purple), $V_{CD}$ (red), and $I_{AB}$ (cyan).

## *B. Blanking Interval*

To avoid the offset, the two DC side legs are switched in phase for a blanking interval around each voltage zero crossing, so that $S_1$ and $S_3$ or $S_2$ and $S_4$ conduct together, as shown in Fig. 13(d) and (b). $V_{AB}$ is then zero throughout the interval, while each leg keeps its boost operation, so the input current is not interrupted. Since $V_{CD}$ is also close to zero, neither $\lambda_{AB}$ nor $\lambda_{CD}$ changes during the interval.

The interval is timed so that it starts and ends at the center of an active $V_{AB}$ pulse, where the trapezoidal $i_{Lk}$ passes through zero; $C_{pri}$ is realigned to the new $\varphi$, and the AC side gate pair is changed, while $i_{Lk}$ is near zero. The pulse in progress at the start of the interval and the first pulse after it are each applied for half their length and together form one complete pulse, so $\lambda_{AB}$ is zero over the transition, and no offset arises. Because $i_{Lk}$ is zero at both ends of the interval, this holds whether the new pulse train is advanced, as for the capacitive load, or delayed, as for the inductive load. The blanking duration involves a tradeoff between transition reliability and output-current disturbance. A longer interval provides more tolerance to zero-crossing detection uncertainty but increases the duration during which the output current is not actively regulated by the normal power-transfer modulation. Therefore, the blanking duration should be sufficiently long to cover the detection uncertainty while remaining short compared with the grid period. In this prototype, $t_b = 0.2$ ms is selected, which is about 1.2% of the 60-Hz grid period.

On the grid side, no power is transferred during the interval, and the output current freewheels and decays with the time constant $\tau = L_{loop}/R_{loop}$ of the freewheeling loop.

$$I_{AC}(t) = I_{ACmax} \sin(\omega_g t_s)\, e^{-\frac{t - t_s}{\tau}}, \quad t_s \le t \le t_s + t_b \tag{16}$$

where $t_s$ is the start of the interval. This exponential decay neglects the switching-device voltage drops and other parasitic effects in the freewheeling path. When normal operation resumes, the output current returns to its reference with a small step, because the reference has moved on during the interval. By aligning the beginning and ending instants with the zero-current points of the leakage-inductor current, the proposed transition preserves the current boundary condition. Meanwhile, the complementary half-pulse arrangement maintains the volt-second balance of the DC-side bridge. Therefore, the resulting current deviation is minimized. The measured transition with the blanking interval is shown in Fig. 26 in Section V.

## *C. Operation with Blanking Time*

Fig. 17 shows the operation around a voltage zero crossing with the blanking interval for the capacitive load; the yellow, red, and blue regions mark the operation before, during, and after the interval.

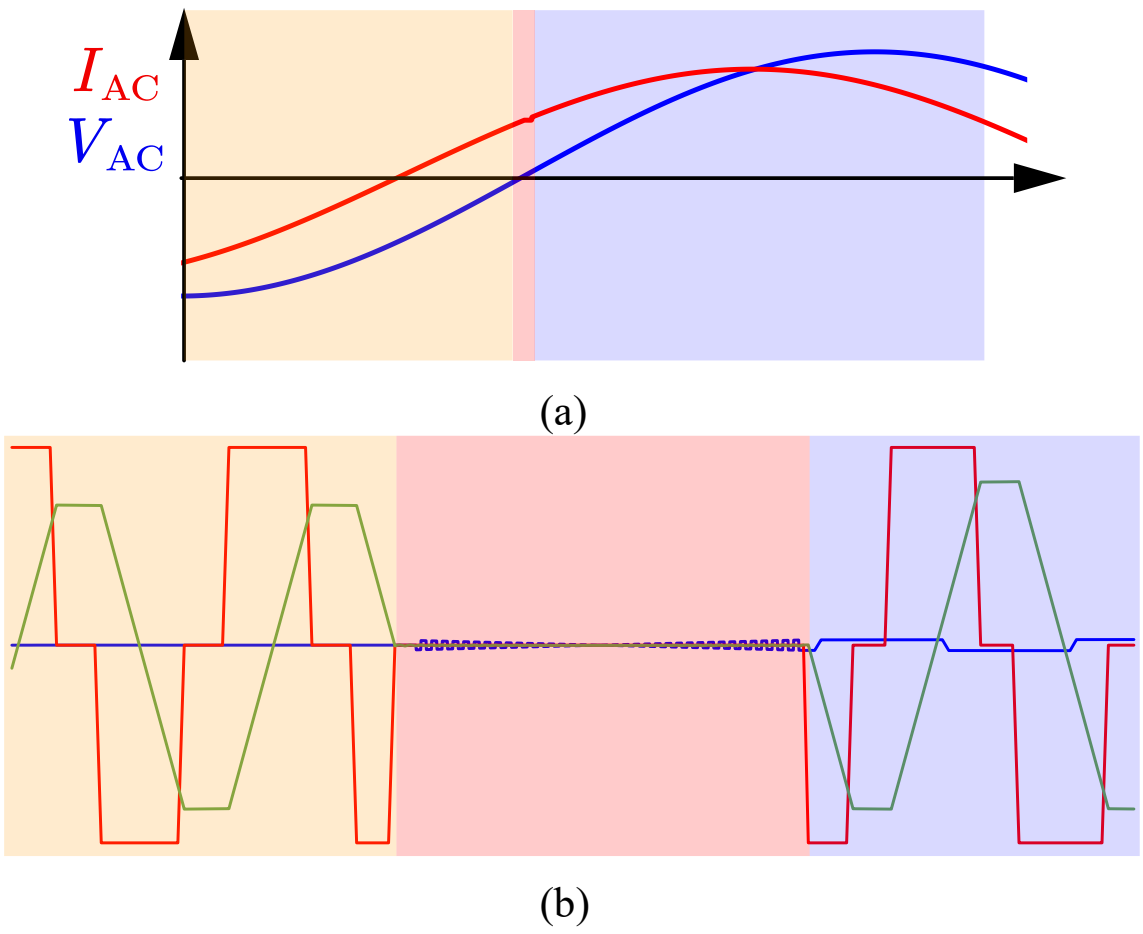

Fig. 17. (a) $V_{AC}$ and $I_{AC}$ over part of a line cycle. (b) $V_{AB}$, $V_{CD}$, and $i_{Lk}$ at the switching-period scale; the blanking interval is compressed.

**1. Before the interval** (yellow), $V_{AC}$ is still negative while the leading $I_{AC}$ is already positive, so the converter operates in the reverse-power mode 1 with $\varphi = -\varphi_z$, and the gate pair $G_{5a}$, $G_{6a}$ is kept on. $i_{Lk}$ is the zero-mean trapezoid of (12). The interval begins at the center of an ($S_2$, $S_3$) pulse, where $i_{Lk}$ has fallen from $\Delta I/2$ to zero.

**2. During the interval** (red), $V_{AB} = 0$, and only the small $V_{CD}/N$ acts on $L_k$, so $i_{Lk}$ stays near zero. Within the interval, $C_{pri}$ is realigned to $+\varphi_z$, and the gate pair kept on is changed to $G_{5b}$, $G_{6b}$. On the grid side, the output current freewheels and decays according to (16).

**3. After the interval** (blue), $V_{AC}$ and $I_{AC}$ are both positive, and the converter operates in the forward-power mode 2 with $\varphi = \varphi_z$. The DC side bridge resumes with the second half of an ($S_2$, $S_3$) pulse, so $i_{Lk}$ falls from zero to $-\Delta I/2$ and continues as the zero-mean trapezoid without offset. The output current then returns to its reference after a short deviation around each voltage zero crossing.

## *D. Control Implementation*

The control block diagram of the proposed single-stage microinverter is shown in Fig. 18.

The input voltage $V_{in}$, the grid phase angle $\omega_g t$ obtained from the phase-locked loop (PLL), and the sign of $P_{AC}$ obtained from the sign block are fed into the $d_p$ and $\varphi$ calculation, which follows the design procedure of Section II. First, $P_{AC}(t)$ is calculated from (2) with the reference amplitude $I_{ACmax}$ and PF angle $\theta$ of the output current, $U_{cp}$ from (7), and $d_p$ from (8).

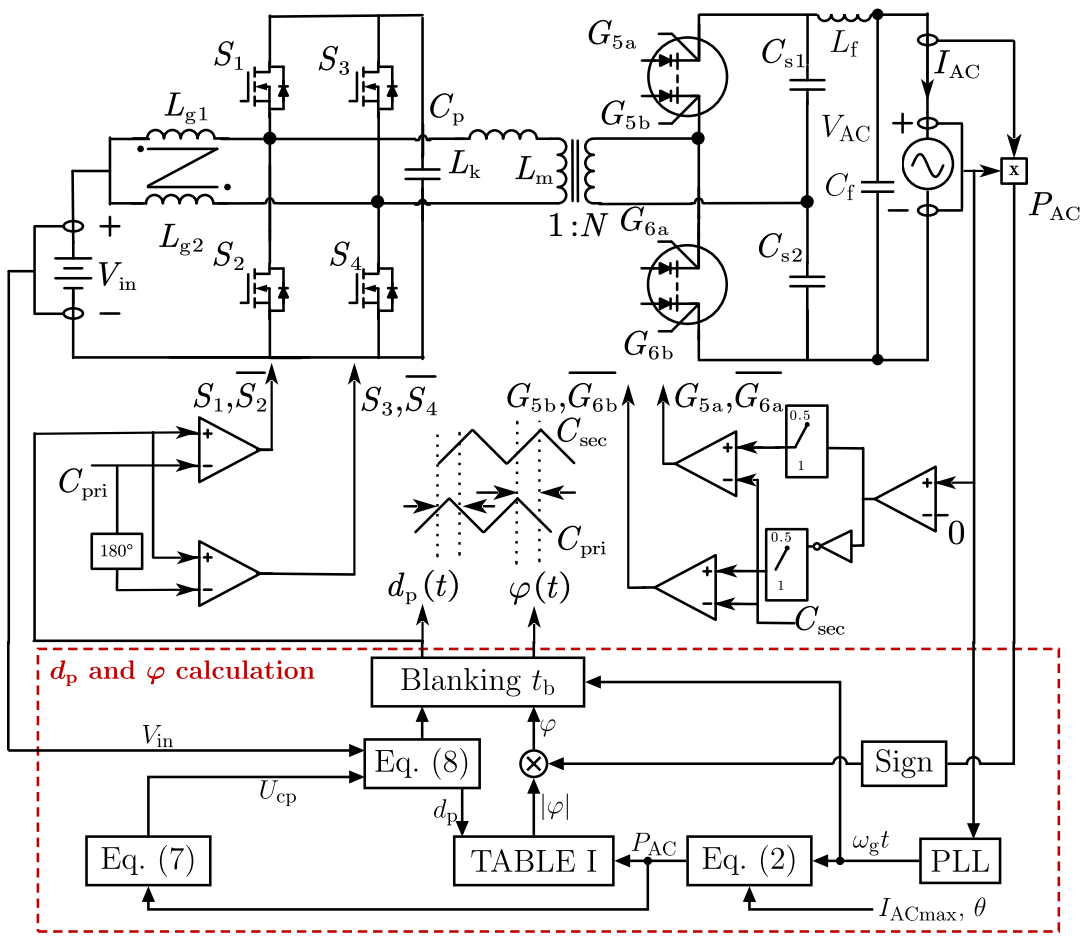

Fig. 18. Control block diagram with the calculation of $d_p$ and $\varphi$.

Then, with $d_p$ known, $|\varphi|$ is obtained by equating the power transferred by the DAB in TABLE I with $P_{AC}(t)$, using the expression of the DAB mode A–D in which the solution lies, and the sign of $P_{AC}$ sets the polarity of $\varphi$, as listed in TABLE II. TABLE II thus gives only the polarity of $\varphi$ and the AC side gate pair, not the magnitude of $\varphi$.

Finally, the blanking interval of Section IV-B is applied around each voltage zero crossing located by $\omega_g t$. In the load tests of Section V there is no grid, and $\omega_g t$ is generated by the controller itself. In the prototype, $d_p$ and $\varphi$ are calculated offline for each $\omega_g t$ and stored in a look-up table. The controller is open-loop with respect to the output current: $d_p$ and $\varphi$ follow directly from $V_{in}$ and the grid phase angle, so that the modulation is evaluated without influence of a current regulator.

The primary-side and secondary-side legs are modulated by two carriers, $C_{pri}$ and $C_{sec}$, respectively, and $\varphi$ is the phase shift between them. On the primary side, $S_1$ and $S_2$ are driven as a complementary pair, and so are $S_3$ and $S_4$. The two legs are interleaved with a 180° phase shift. On the secondary side, the switching pattern follows the polarity of $V_{AC}$, as listed in TABLE II: when $V_{AC} > 0$, $G_{5b}$ and $G_{6b}$ remain on, while $G_{5a}$ and $G_{6a}$ switch at a 50% duty ratio; when $V_{AC} < 0$, $G_{5a}$ and $G_{6a}$ remain on, and $G_{5b}$ and $G_{6b}$ switch at a 50% duty ratio.

## V. EXPERIMENTAL VERIFICATION

The prototype in Fig. 19, rated at 300 W of active output power, was built to verify the proposed modulation and design method. Its specifications and test parameters are listed in TABLE III.

### *A. Prototype and Test Setup*

The DC side switches are 150-V EPC2305 GaN devices, chosen for their low on-resistance and fast switching. The AC side four-quadrant switches are realized with Navitas NV6428 bidirectional GaN devices. The high-frequency transformer uses a 3C95 ferrite ELP 43/10/28 core to keep the magnetic loss low. The controller, including the $d_p$ and $\varphi$ look-up table, runs on a TI F28379D LaunchPad development board. Components are mounted on both sides of the PCB with top-side cooling to maximize area utilization, and the 200 kHz switching frequency allows a compact transformer. The prototype measures 12.1 cm by 7.1 cm by 1.6 cm, which corresponds to a volume of 137 $cm^3$ and a power density of 2.2 $W/cm^3$ at 300 W, including $C_p$ and the transformer, excluding the controller board and heatsink.

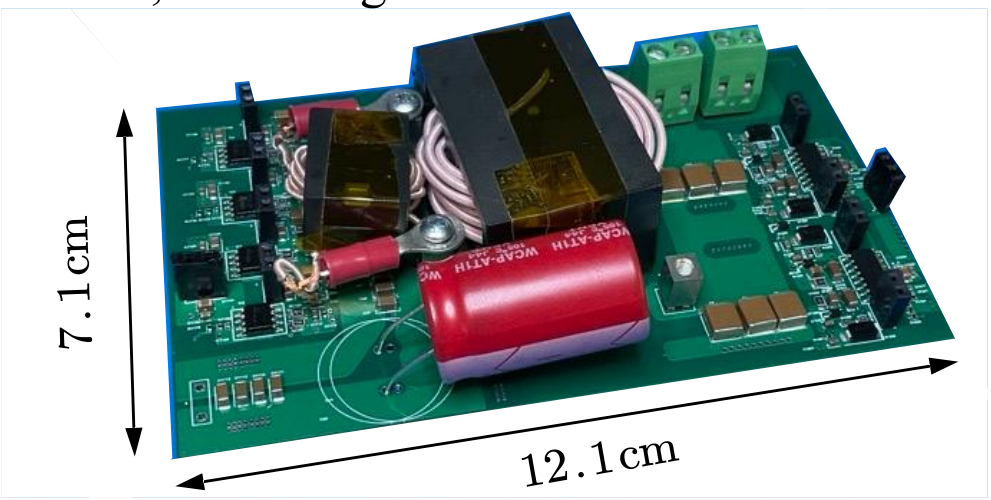

Fig. 19. Photograph of the 300-W prototype.

TABLE III
EXPERIMENTAL CIRCUIT PARAMETERS

| Parameter | Symbol | Value |
| --- | --- | --- |
| Input voltage | $V_{in}$ | 40–60 V |
| AC output voltage | $V_{AC}$ | 120 Vrms |
| Rated active output power | $P_o$ | 300 W |
| Turns number (DC:AC) | $N_p$:$N_s$ | 5:5 |
| Leakage inductance | $L_k$ | 7.4 μH |
| Magnetizing inductance | $L_m$ | 70 μH |
| Switching frequency | $f_s$ | 200 kHz |
| Grid frequency | $f_g$ | 60 Hz |
| Clamping capacitor | $C_p$ | 250 μF |
| DC side switches | $S_1$–$S_4$ | EPC2305 |
| AC side bidirectional switches | $G_5$–$G_6$ | NV6428 |
| AC side capacitor | $C_{s1}$, $C_{s2}$ | 6.6 μF |

A TDK-Lambda GEN60-25 programmable source emulates the PV input. The source is set to a fixed voltage for each test, and the converter is loaded with R, RC, and RL loads (PF = 1, 0.85 leading, and 0.85 lagging, respectively) instead of a grid, so that the PF can be chosen independently of the grid. Waveforms are captured on a 1-GHz Tektronix MSO54B oscilloscope using TCP0030A current probes and THDP0200 differential probes.

### *B. Steady-State Waveforms*

Steady-state performance was measured at $V_{in} = 40$ V and the rated active output power of 300 W under three load conditions: PF = 1, PF = 0.85 leading, and PF = 0.85 lagging. At PF = 0.85, the same active power corresponds to an apparent power of 353 VA, so the grid current and the ripple power are 18% higher than at unity PF.

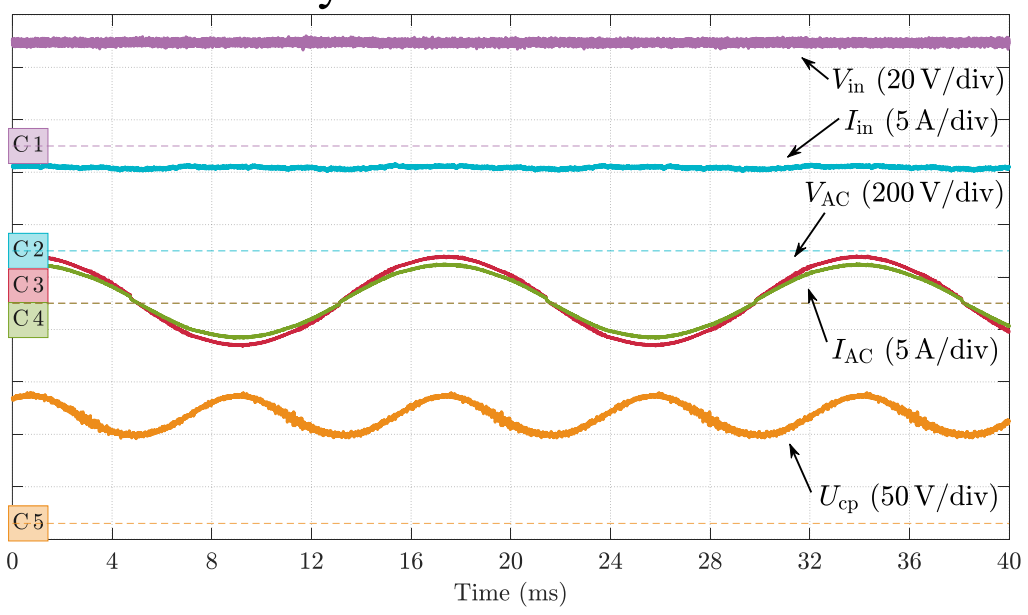

Fig. 20. Steady-state waveforms at $V_{in} = 40$ V and full load under PF = 1.

Fig. 20 to Fig. 22 show $V_{in}$, $I_{in}$, $V_{AC}$, $I_{AC}$, and $U_{cp}$ at $V_{in} = 40$ V and full load under PF = 1, 0.85 leading, and 0.85 lagging, respectively. In all three cases, $V_{in}$ and $I_{in}$ remain nearly constant over the grid cycle, with no visible double-line-frequency ripple. The 120-Hz component of $I_{in}$ is less than 1% of its DC value. Furthermore, the measured THD of $I_{AC}$ is 2.9%, 2.8%, and 2.8% under PF = 1, 0.85 leading, and 0.85 lagging, respectively. Meanwhile, $U_{cp}$ swings at twice the line frequency, so that the clamping capacitor, rather than the DC source, absorbs the double-line-frequency power. These results show that the proposed modulation maintains APD and a sinusoidal output current under all three loads.

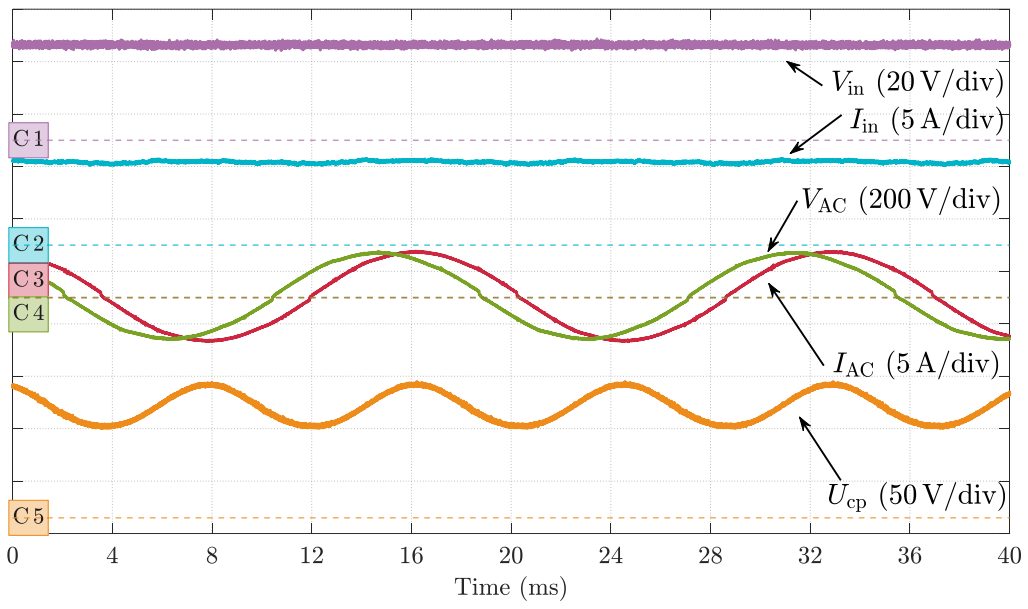

Fig. 21. Steady-state waveforms at $V_{in}$ = 40 V and full load under PF = 0.85 leading.

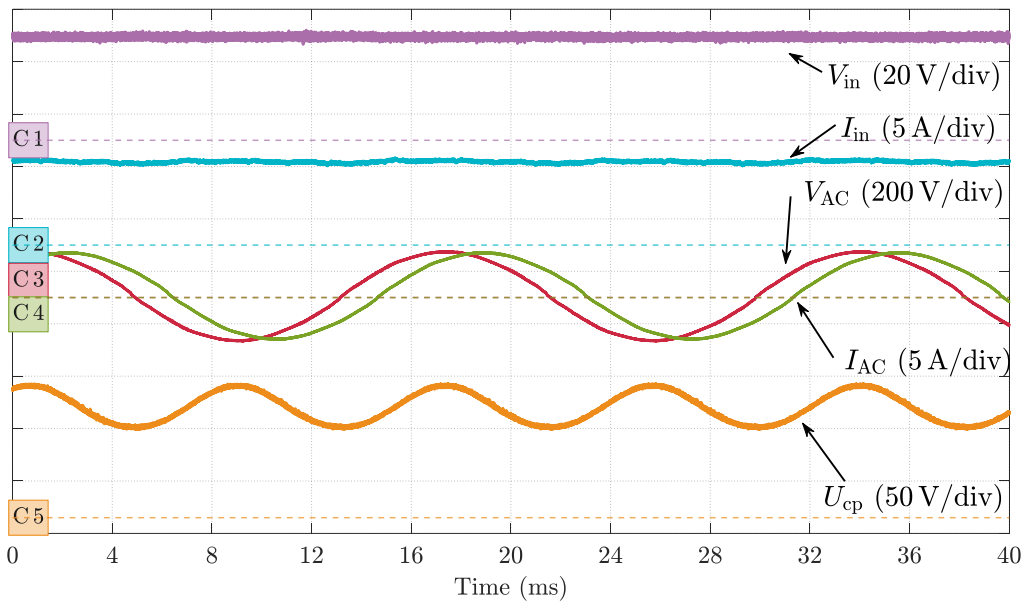

Fig. 22. Steady-state waveforms at $V_{in}$ = 40 V and full load under PF = 0.85 lagging.

## *C. Transformer Waveforms*

Fig. 23-Fig. 25 show the transformer waveforms under the three load conditions: the DC side bridge voltage $V_{AB}$, the transformer current $I_{AB}$, and the AC side bridge voltage $V_{CD}$. In each figure, (a) contains both voltage zero crossings of a grid cycle, and (b) magnifies the two switching periods inside the dashed box in (a).

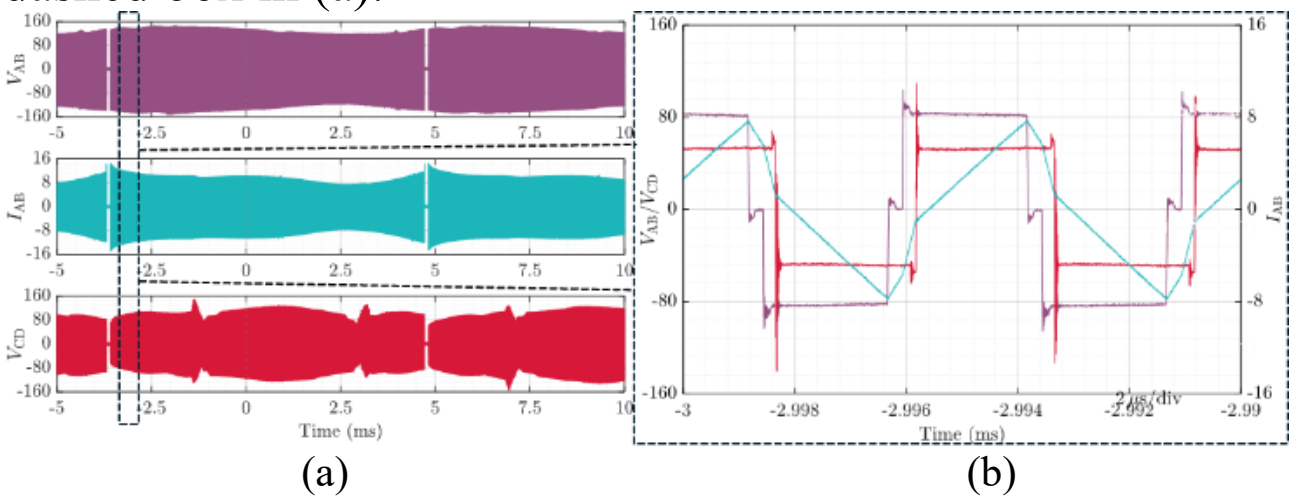

Fig. 23. Transformer steady-state waveforms at PF = 1: (a) $V_{AB}$, $I_{AB}$, and $V_{CD}$ and (b) two switching periods inside the dashed box in (a).

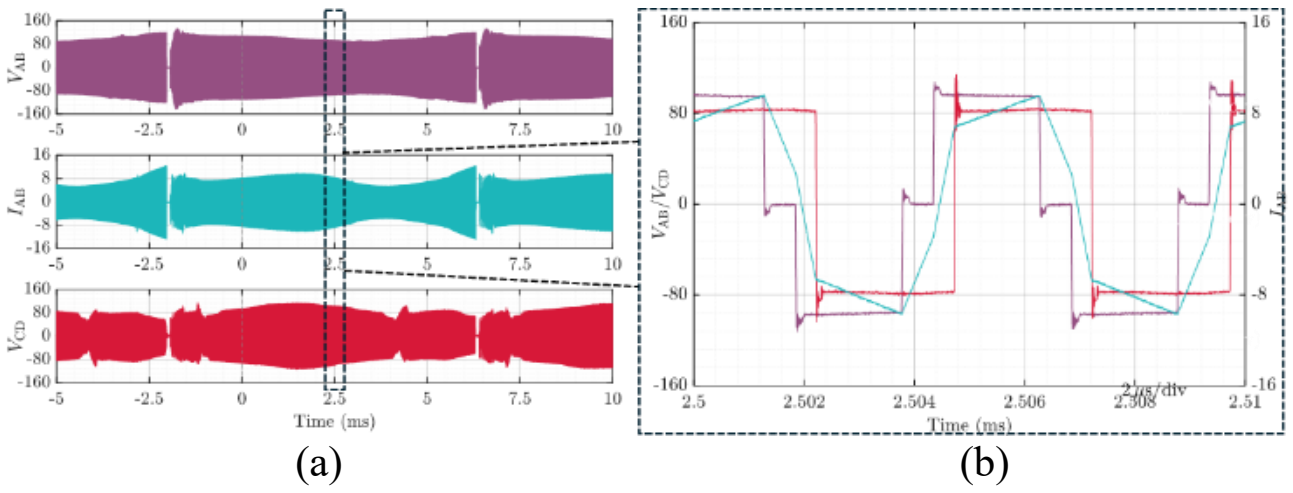

Fig. 24. Transformer steady-state waveforms at PF = 0.85 leading: (a) $V_{AB}$, $I_{AB}$, and $V_{CD}$ and (b) two switching periods inside the dashed box in (a).

Over the grid cycle, the envelope of $I_{AB}$ changes as the modulation adjusts $d_p$ and $\varphi$. $V_{AB}$, $I_{AB}$, and $V_{CD}$ are interrupted once per half cycle, at the voltage zero crossings, where the blanking interval of Section IV-B is applied.

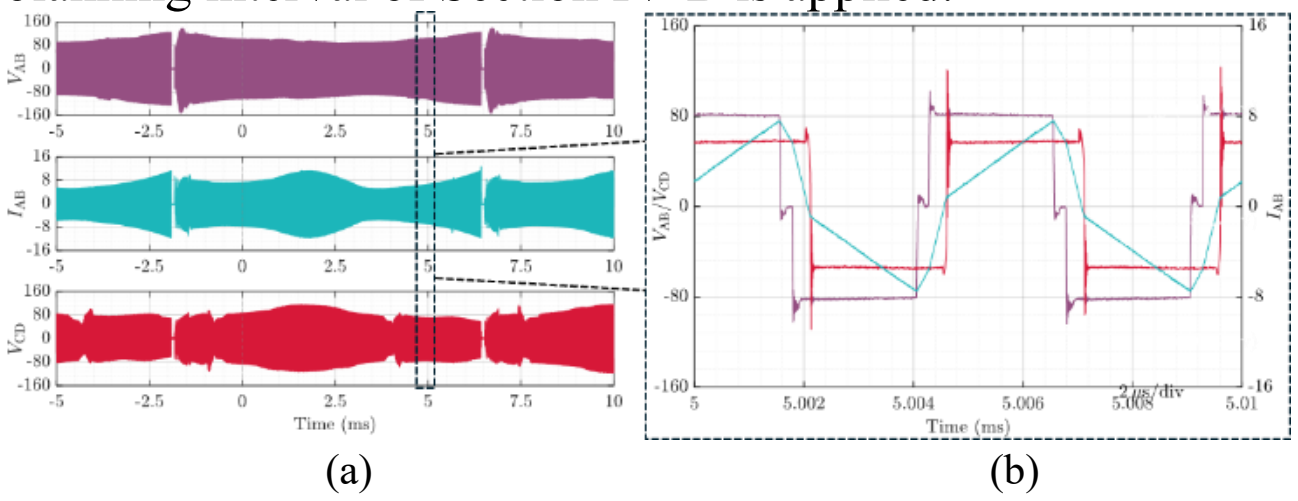

Fig. 25. Transformer steady-state waveforms at PF = 0.85 lagging: (a) $V_{AB}$, $I_{AB}$, and $V_{CD}$ and (b) two switching periods inside the dashed box in (a).

Apart from short spikes at the edges of each gap, which are caused by the ringing of $L_k$ with the switch output capacitances when the bridge leaves and re-enters the blanking state, the envelope of $I_{AB}$ remains symmetric about zero after each interruption, so no visible DC offset is left in the transformer current, as predicted in Section IV-B. The same waveform pattern is obtained at PF = 1 and at PF = 0.85 leading and lagging, which confirms that the modulation operates as intended under all three loads.

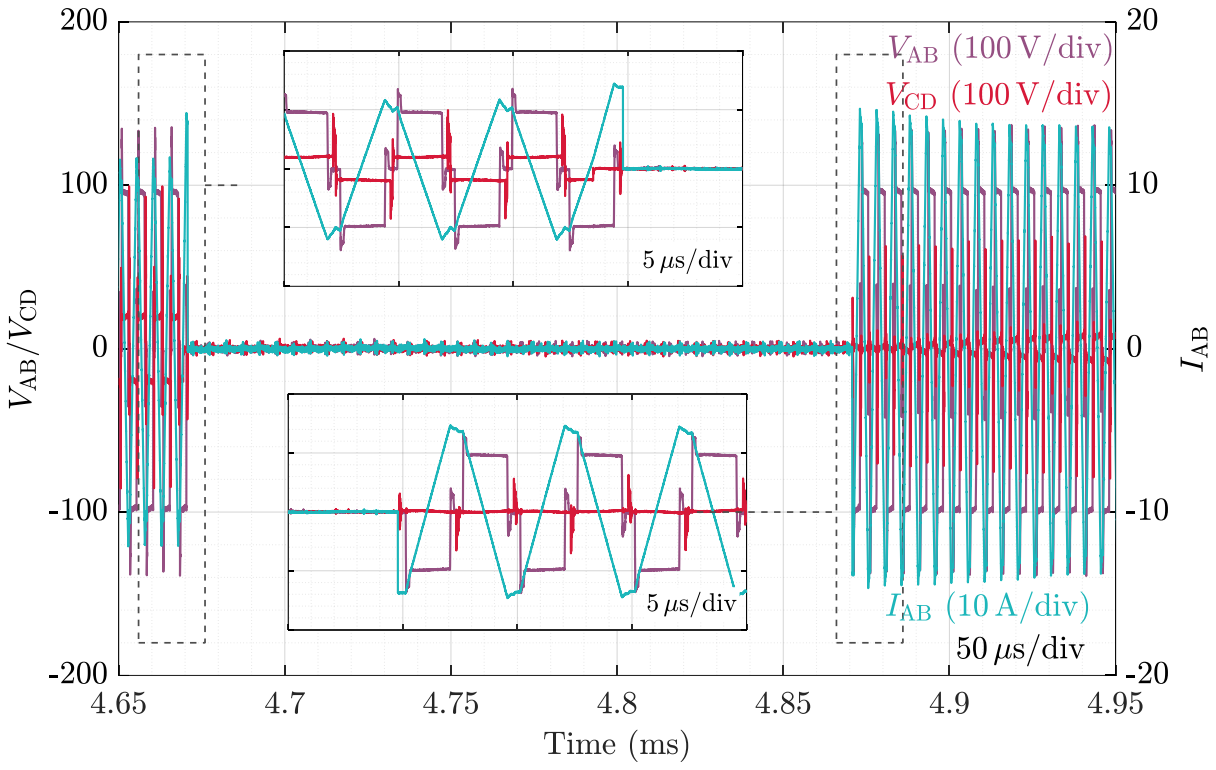

Fig. 26. Measured waveforms around a voltage zero crossing with the blanking interval at $V_{in}$ = 40 V: $V_{AB}$ (purple), $V_{CD}$ (red), and $I_{AB}$ (cyan). The insets enlarge the beginning and the end of the interval.

To compare directly with Fig. 16, the complete transition with the blanking interval was measured at $V_{in}$ = 40 V, as shown in Fig. 26. Before the interval, $I_{AB}$ alternates symmetric about zero. $V_{AB}$, $V_{CD}$, and $I_{AB}$ are then held near zero for 0.2 ms, the blanking time $t_b$, and $I_{AB}$ stays almost 0 during this time. When switching resumes, $I_{AB}$ again alternates symmetrically about zero, so no DC offset appears, unlike the shifted $I_{AB}$ in Fig. 16.

## *D. Efficiency and Loss Breakdown*

Efficiency was recorded with a Keysight PA2203A IntegraVision power analyzer. Fig. 27 plots it against the load percentage under PF = 1, 0.85 leading, and 0.85 lagging. All three curves peak at 75% load, at 96.9%, 96.3%, and 96.2%, respectively, and remain at 96.7%, 96.2%, and 96.1% at full load, which corresponds to measured losses of 10.2 W, 11.9 W, and 12.2 W.

This efficiency is obtained with the parameters in TABLE III and the proposed modulation strategy. The loss breakdown at $V_{in}$ = 40 V and full load, calculated from conduction, switching, and core loss models, is summarized in Fig. 28. The calculated total losses are 9.9 W, 11.4 W, and 11.7 W under R, RC, and RL loads, respectively, which are 0.3–0.5 W below the measured losses. The difference is attributed to losses not included in the models, mainly the gate-driver and auxiliary supply power, the losses of the boost inductors $L_{g1}$ and $L_{g2}$, and the reverse conduction of the GaN devices during the dead time. Most of the loss is dissipated in the semiconductor devices and the transformer, and the rest stems from parasitic elements such as via resistance, the equivalent series resistance (ESR) of the power and decoupling capacitors, and the resistance of high-current PCB traces. Compared with the R load, the RC and RL loads mainly increase the conduction losses of the AC side devices and of the transformer, because the larger grid current at the same active power raises the RMS values of the grid and transformer currents, whereas the transformer core loss remains nearly unchanged.

TABLE IV
COMPARISON WITH PRIOR WORK

| Ref. | Topology | Extra component for APD | Tested loads | Power density | Peak Efficiency (output power) |
|---|---|---|---|---|---|
| [18] | DAB-based | One capacitor | R, RL, RC | 0.2 $W/cm^3$ | 89.2% (500 W) |
| [19] | DAB-based | One capacitor | R | 0.2 $W/cm^3$ | 89.3% (500 W) |
| [22] | DAB-based | Two switches, one capacitor, one inductor | R | 0.2914 $W/cm^3$ | 95.3% (400 W) |
| [23] | Buck-based | Two switches, one capacitor, one inductor | R | 1.278 $W/cm^3$ | 93% (300 W) |
| [24] | DAB-based | Four switches, two capacitors | R | 0.2131 $W/cm^3$ | 91.3% (300 W) |
| [25] | Flyback-based | Four diodes, two switches, one capacitor | R | 0.419 $W/cm^3$ | 93% (100 W) |
| This work | DAB-based | No extra component | R, RL, RC | 2.2 $W/cm^3$ | 96.9% (225 W) |

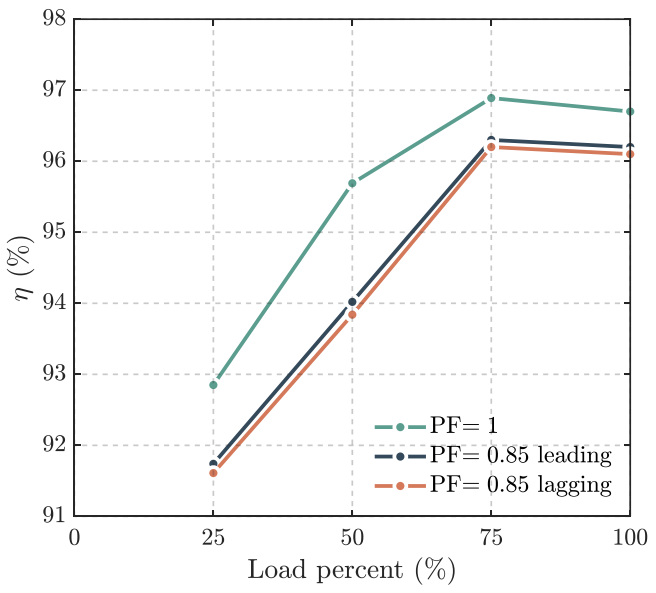

Fig. 27. Measured efficiency versus load under PF = 1, 0.85 leading and lagging.

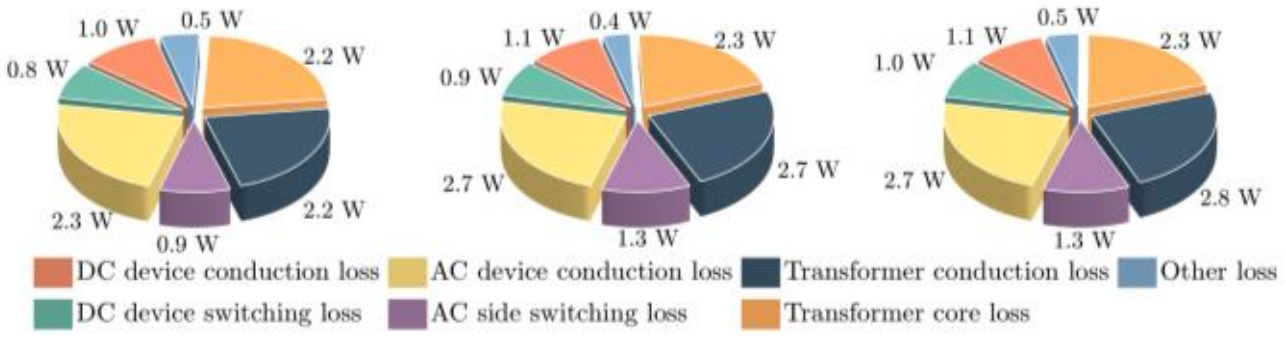

(a) (b) (c)

Fig. 28. Loss breakdown at $V_{in}$ = 40 V and full load under (a) PF = 1, (b) PF = 0.85 leading, (c) PF = 0.85 lagging.

### *E. Comparison With Prior Work*

TABLE IV compares the proposed converter with the APD solutions in [18], [19], [22], [23], [24], [25]. The designs in [22]–[25] add switches, diodes, inductors, or capacitors to the power stage, which increases component count, cost, and control complexity. The designs in [18] and [19] use a single capacitor, but their power density is only 0.2 $W/cm^3$ and their efficiency is below 90% at 500 W. In contrast, the proposed converter achieves APD with no additional power-stage component, by using the clamping capacitor that the current-fed DAB already contains. Its power density of 2.2 $W/cm^3$ is 1.7 times that of the best of the compared designs. Its peak efficiency of 96.9% is 1.6 percentage points above the highest value in the table. The compared designs were tested at different power levels, from 100 W to 500 W, so the figures indicate a trend rather than an exact ranking. As TABLE IV shows, apart from [18], the proposed converter is the only one tested under R, RL, and RC loads, and the only one whose efficiency and losses are reported under all three.

## VI. CONCLUSION

This article presents a modulation strategy and a design framework for a single-stage current-fed DAB microinverter with intrinsic APD. With the clamping capacitor of the current-fed DAB serving as the energy buffer, the double-line-frequency input current is suppressed without extra power-stage components. Through bidirectional power transfer, the converter maintains APD under resistive, capacitive, and inductive loads. The clamping capacitance and its peak voltage are selected from the APD and power-transfer constraints. At the voltage zero crossings, the phase shift reverses its polarity; a volt-second analysis of the DAB equivalent circuit shows that applying this step directly shifts the leakage-inductor current by a DC offset that decays only slowly, whereas a blanking interval that starts and ends at the center of a DC side bridge voltage pulse, where the leakage-inductor current crosses zero, avoids this offset. Measurements on a 300-W prototype show a nearly constant input current under all three loads, a decoupling capacitance more than 95% smaller than with DAB-based passive decoupling, a peak efficiency of 96.9%, and a power density of 2.2 $W/cm^3$. The approach therefore offers a route to more reliable and more compact single-stage microinverters. Closed-loop control, MPPT, and grid-connected operation, including the sensitivity of the look-up table to component tolerances, are left for future work.